\documentclass[aps,prx,reprint,twocolumn,superscriptaddress,longbibliography]{revtex4-2}
\usepackage{graphicx}
\usepackage{amsmath,amssymb,bm}
\usepackage[hidelinks]{hyperref}
\usepackage[normalem]{ulem}
\usepackage{xcolor}
\DeclareMathOperator{\Tr}{Tr}
\DeclareMathOperator{\tr}{tr}
\DeclareMathOperator{\Var}{Var}

\newcommand{\id}{\mathrm{id}}
\newcommand{\dd}{\mathrm d}
\newcommand{\ket}[1]{\lvert #1\rangle}
\newcommand{\bra}[1]{\langle #1\rvert}
\newcommand{\Kav}{K_{\mathrm{av}}}
\newcommand{\KavQ}{K_{\mathrm{av},Q}}
\newcommand{\Kpr}{K_{\mathrm{probe}}}
\newcommand{\KprQ}{K_{\mathrm{probe},Q}}
\newcommand{\beq}{\begin{equation}}
\newcommand{\eeq}{\end{equation}}
\newcommand{\beqn}{\begin{eqnarray}}
\newcommand{\eeqn}{\end{eqnarray}}

\begin{document}

\title{Mermin-Wagner constraints on local decoherence}

\author{Ruochen Ma}

\affiliation{Kavli Institute for Theoretical Physics, University of California, Santa Barbara, CA 93106, USA}

\author{Abhijat Sarma}

\affiliation{Department of Physics, University of California,
Santa Barbara, CA 93106, USA}

\author{Cenke Xu}

\affiliation{Department of Physics, University of California,
Santa Barbara, CA 93106, USA}

\begin{abstract}

Strong-to-weak spontaneous symmetry breaking (SWSSB) concerns whether two states that differ by a pair of distant opposite charges remain distinguishable after local decoherence, measured by their fidelity. We establish an analog of the Mermin-Wagner theorem for this problem. We consider a symmetric product state of rotors with a continuous symmetry, either Abelian or non-Abelian, subject to generic local noise. Our only additional assumption is that the charge per site remains finite, a condition satisfied by a finite-time local Lindbladian evolution. We show that the fidelity decays with the charge separation at least as fast as a power law in two dimensions, and at least exponentially in one dimension. Thus, local noise cannot induce long-range SWSSB of a continuous symmetry in two dimensions or below. Our proof relies on an explicit decoder based on a collective charge measurement. Using a smooth symmetry rotation, we construct a measurement that is insensitive to local noise yet detects the distant charge pair. For non-Abelian symmetries such as $\mathrm{SU}(2)$, a renormalization-group analysis of a replica field theory suggests that spin-wave interactions lead to exponential decay of the fidelity even in two dimensions. The corresponding correlation length is expected to grow at most exponentially with the noise strength.

\end{abstract}
\maketitle

\section{Introduction}
\label{sec:introduction}

Protecting quantum information against local decoherence is a central challenge for quantum memories. For memories based on simple topologically ordered states~\cite{Kitaev2003Anyons}, it has long been known that a decoder recovers the stored information as long as the error rate stays below a threshold~\cite{Dennis2002TopologicalMemory}. Recent developments in mixed-state phases of matter offer another perspective on this operational task: the decodability of the stored information is intrinsically tied to the phase of the decohered state, so the states above and below the threshold belong to distinct phases~\cite{Coser2019MixedPhases,deGroot2022SPT,Ma2023AverageSPT,Sang2024MixedPhases,Sang2025MarkovLength,Fan2024Diagnostics,Bao2026Errorfield,Lee2023Decoherence}. In particular, for the toric code, the two phases are separated by the incoherent proliferation of the anyons created by the noise~\cite{Fan2024Diagnostics,Bao2026Errorfield,Lee2023Decoherence}, which is dual to a novel pattern of spontaneous symmetry breaking in mixed states~\cite{Lee2023Decoherence}. Now known as ``strong-to-weak spontaneous symmetry breaking'' (SWSSB), this phenomenon has since been studied systematically in theory~\cite{Lessa2025SWSSB,Wang2026Review}, and probed experimentally~\cite{Wang2026Observation,wei2026strongtoweakspontaneoussymmetrybreaking}.

Physically, SWSSB asks whether two noise-corrupted states $\rho$ and $\sigma$, both strongly symmetric under a symmetry $G$ ~\cite{Buca2012Symmetry,Albert2014Symmetries}, are distinguishable~\cite{Lessa2025SWSSB,Sala2024Purification}. Here $\sigma$ is obtained from $\rho$ by inserting a pair of distant opposite charges, which combine, or ``fuse,'' into a symmetry singlet. The distinguishability is measured by the Uhlmann fidelity $F(\rho,\sigma)=\bigl\|\sqrt{\rho}\sqrt{\sigma}\bigr\|_1$, dubbed the fidelity correlator~\cite{Lessa2025SWSSB}. When it vanishes as the distance between the charges increases, the two states are asymptotically distinguishable, and we say that the strong symmetry is intact. If it approaches a nonzero value, $\rho$ has SWSSB. Such a definition has an operational meaning: without SWSSB there exists, in principle, a measurement that distinguishes the two states with a success probability approaching one at large separation, and vice versa~\cite{Helstrom1969Detection,Fuchs1999Distinguishability}. Remarkably, when $G$ is Abelian, the fidelity correlator can be computed under certain simple local noise models. There the density matrix is often diagonal in the local charge basis, and the problem maps to a disordered statistical-mechanics (stat-mech) model in equilibrium~\cite{Dennis2002TopologicalMemory,Fan2024Diagnostics,Bao2026Errorfield,Lee2023Decoherence,Lessa2025SWSSB}. Operationally, this model is related to the success rate of the optimal decoder, based on Bayesian inference from on-site charge measurements. For example, in two dimensions and for $G=\mathbb{Z}_2$ with incoherent charge noise, the mapping to the random-bond Ising model gives a finite threshold for SWSSB~\cite{Dennis2002TopologicalMemory,Lee2023Decoherence,Lessa2025SWSSB}. For $G=\mathrm{U}(1)$, the mapping to a disordered XY model gives at most quasi-long-range order~\cite{Kosterlitz1973Ordering,Temkin2025ChargeInformed,Hauser2026Hydrodynamics, sarma2026strongtoweakspontaneoussymmetrybreaking}.

It is known that for generic local stat-mech models in two or fewer spatial dimensions at finite temperature, the Mermin-Wagner theorem excludes true symmetry-breaking order of a continuous symmetry~\cite{MerminWagner1966,Hohenberg1967,Dobrushin1975Symmetry,Pfister1981Symmetry,Frohlich1981Symmetry}. Inspired by the stat-mech mapping, which exists for certain specific noise, it is natural to ask whether there is a similar bound for SWSSB. Consider a symmetric, short-range-correlated state, e.g., a product state, subject to generic local noise that preserves a continuous strong symmetry. Is there a general bound that excludes the onset of SWSSB in two dimensions and below? And equivalently, for the decoding task, can we design a measurement protocol that reliably distinguishes the two states $\rho$ and $\sigma$ as the separation between the charges grows, at any noise rate and for any such noise?

The question becomes even more intriguing when $G$ is non-Abelian, e.g., $\mathrm{SU}(2)$, where the local charges (``irreps'') can fuse in more than one way. The noise creates entangled singlet pairs, so the density matrix is no longer diagonal in any local basis. A recent work~\cite{Sala2026FusionTree} shows that, with only on-site charge measurements, one cannot reliably distinguish the two states at any nonzero noise rate when the inserted charges have integer spins. What, then, is the long-distance behavior of the intrinsic fidelity correlator for a non-Abelian continuous symmetry? Can a measurement protocol, necessarily nonlocal~\cite{Sala2026FusionTree}, reliably distinguish the two states at large separation? Very recently, the authors of the current paper showed that, in certain two-dimensional systems under strongly symmetric local noise, the fidelity correlator of distant charges in the fundamental representation decays exponentially at any noise rate, when the non-Abelian symmetry is large enough, e.g., $\mathrm{Sp}(N)$ with sufficiently large $N > N_c$~\cite{Sarma2026ThresholdFree}. However, for the most physically relevant symmetry such as SU(2) and general inserted charges, the situation remains unclear.

In this work, we establish a general Mermin-Wagner theorem for local decoherence on a lattice of rotors. For any continuous symmetry, Abelian or non-Abelian, the fidelity correlator in two dimensions decays at least as a power law of the separation $r$ between the inserted charges,
\begin{equation}
F(\rho,\sigma)\le C\,r^{-\eta},\qquad \eta>0.
\label{eq:intro-bound}
\end{equation}
In one dimension it instead decays at least exponentially. These bounds hold at any noise probability, as long as the noise leaves a finite charge on each site. For noise generated by a local Lindbladian, this means that it acts for a finite time. The strong symmetry is therefore intact in two dimensions or below. The bound comes from an explicit decoder, in which a nonlocal charge measurement is built upon a symmetry rotation whose angle varies slowly in space. Such a smooth rotation almost commutes with the local symmetric noise, which inserts nearby charges that fuse into a singlet. In contrast, the two probe charges in $\sigma$ are far apart and are rotated differently. Averaging over these rotations then gives a measurement that detects only singlet pairs inserted at the scale over which the rotation angle varies. In two dimensions or below, the rotation can be made smooth enough that this measurement is insensitive to the local noise. The same mechanism underlies the Mermin-Wagner theorem in equilibrium~\cite{MerminWagner1966,Hohenberg1967}. We then show that such measurements at successive length scales up to $r$ provide independent information that reduces the error. Combining them, the decoder distinguishes $\rho$ and $\sigma$ with a failure rate that decays algebraically with $r$. The bound Eq.~\eqref{eq:intro-bound} then follows from the monotonicity of the fidelity under measurement.

The bound Eq.~\eqref{eq:intro-bound} leaves open whether the fidelity correlator can indeed saturate this power-law form. For $G=\mathrm{U}(1)$ it does, with quasi-long-range order at strong noise~\cite{Temkin2025ChargeInformed,Hauser2026Hydrodynamics, sarma2026strongtoweakspontaneoussymmetrybreaking}. The bound is rigorous and uses only the continuous symmetry and the locality of the noise. For a non-Abelian symmetry, however, it misses an important piece of physics, the interactions between spin waves, which we treat with field theory. In equilibrium, such interactions drive a two-dimensional stat-mech model to a disordered phase with exponentially decaying correlations~\cite{Polyakov1975,BrezinZinnJustin1976}. We ask whether the same happens under local decoherence, for $\mathrm{SU}(2)$ rotors subject to a simple noise model that inserts singlet pairs of spin-$\tfrac12$ charges on neighboring sites. Using a replica field theory, we relate the fidelity correlator to a correlation function of a nonlinear sigma model, whose stiffness is set by the noise strength. A renormalization-group (RG) analysis then suggests that the spin-wave interactions reduce the stiffness at long distances, as in equilibrium. We therefore expect that for $\mathrm{SU}(2)$ the fidelity correlator decays faster than the bound, i.e., exponentially at large separation, with a correlation length that grows at most exponentially with the noise strength.

The rest of the paper is organized as follows. In Sec.~\ref{sec:mw}, we construct the decoder and establish the bound Eq.~\eqref{eq:intro-bound} for a general continuous symmetry, together with the exponential bound in one dimension. In Sec.~\ref{sec:rg}, we turn to $\mathrm{SU}(2)$ rotors, derive the replica field theory, and present the RG argument for the exponential decay of the fidelity correlator. We conclude in Sec.~\ref{sec:conclusion}. Technical details are given in the appendices.

\section{A Mermin-Wagner bound for local decoherence}
\label{sec:mw}

\subsection{The Channel}

In this section, we establish the bound Eq.~\eqref{eq:intro-bound}. We introduce the rotor model and the local noise, and then construct the measurement that distinguishes the noisy states with and without the probe charges. Consider rotors of a compact connected Lie group $G$ on a regular two-dimensional lattice, with the regular representation $L^2(G)$ on each site. The generalized group basis satisfies the orthonormality condition $\langle g|g'\rangle=\delta_G(g^{-1}g')$, where $\delta_G$ is the delta function on $G$. The initial state is a product of on-site singlets,
\begin{equation}
\ket{\Psi_0}=\bigotimes_i\ket{+}_i,
\qquad
\ket{+}=\int_G\dd g\,\ket{g},
\label{eq:initial-state}
\end{equation}
where the Haar measure is normalized. We first consider the strongly symmetric local noise~\cite{Sala2026FusionTree}
\begin{equation}
\begin{aligned}
\mathcal E&=\prod_{\langle ij\rangle}\mathcal E_{ij},\\
\mathcal E_{ij}(\cdot)
&=\sum_\lambda p_\lambda\sum_{a,b=1}^{d_\lambda}
K^\lambda_{ab;ij}(\cdot)\bigl(K^\lambda_{ab;ij}\bigr)^\dagger,
\end{aligned}
\label{eq:local-noise}
\end{equation}
with Kraus operators
\begin{equation}
K^\lambda_{ab;ij}
=\frac{1}{\sqrt{d_\lambda}}D^\lambda(g_i^{-1}g_j)_{ab}.
\label{eq:insertion-kraus}
\end{equation}
Here $\lambda$ labels an irrep of $G$, $d_\lambda$ is its dimension, and $D^\lambda$ is its unitary representation matrix. In the group basis, the Kraus operator in Eq.~\eqref{eq:insertion-kraus} multiplies a state by the $(a,b)$ matrix element, and its adjoint by the complex conjugate. It inserts an irrep and its dual at the two endpoints, fused to a singlet. The probabilities satisfy $p_\lambda\ge0$ and $\sum_\lambda p_\lambda=1$, with the trivial irrep included. Every Kraus operator commutes with the global left rotation $\mathcal U(h)=\prod_iU_i(h)$, where $U_i(h)\ket{g_i}=\ket{hg_i}$. On the rotor Hilbert space, these local noise channels commute.

More generally, our bound holds for generic local noise that preserves the strong symmetry. By this we mean a fixed number of layers of local quantum channels, still denoted by $\mathcal E$, which act on $\ket{\Psi_0}$ and are strongly symmetric~\cite{Buca2012Symmetry,Albert2014Symmetries} under the global left rotation. The light cone of the noise is then bounded by a radius $\ell$ that is independent of the system size. The Kraus operators need not commute with each other or be diagonal in the group basis. The noise can therefore be coherent, for example a layer of symmetric unitary gates. We assume that the mean-square charge per site remains uniformly finite after the noise:
\begin{equation}
\sup_i\sum_{a=1}^{\dim G}\bigl\langle(T_i^a)^2\bigr\rangle_\rho
\le C_0<\infty,
\qquad
\rho=\mathcal E(\ket{\Psi_0}\bra{\Psi_0}).
\label{eq:charge-moment}
\end{equation}
The $T_i^a$ are on-site generators corresponding to an orthonormal basis of the Lie algebra, with respect to a fixed invariant inner product. For $G=\mathrm{SU}(2)$, the sum is the on-site total spin squared, $\mathbf J_i^2$, and the noise in Eq.~\eqref{eq:local-noise} on a lattice with coordination number $z$ gives $\langle\mathbf J_i^2\rangle_\rho=z\sum_J p_J J(J+1)$. The assumption thus requires a sufficiently small weight on higher irreps. We set the lattice spacing to one and use $a$ for a fixed short-distance cutoff.

We use the fidelity correlator as the order parameter for SWSSB~\cite{Lessa2025SWSSB,Sala2024Purification,Sala2026FusionTree}. Let $\sigma_\Gamma=\Phi^\Gamma_{xy}(\rho)$ denote the state obtained from $\rho$ by inserting a pair of probe charges at $x,y$, in a nontrivial irrep $\Gamma$ and its dual, fused to a singlet. The insertion channel is
\begin{equation}
\Phi^\Gamma_{xy}(\cdot)
=\sum_{a,b=1}^{d_\Gamma}
K^\Gamma_{ab;xy}(\cdot)\bigl(K^\Gamma_{ab;xy}\bigr)^\dagger,
\label{eq:probe-channel}
\end{equation}
with the Kraus operators in Eq.~\eqref{eq:insertion-kraus}. The fidelity correlator measures the similarity of the two states. At large separation $r=|x-y|$, the rest of this section will show that it satisfies
\begin{equation}
\begin{aligned}
F_\Gamma(x,y)
&\equiv F(\rho,\sigma_\Gamma)
=\bigl\|\sqrt\rho\sqrt{\sigma_\Gamma}\bigr\|_1\\
&\le C\,r^{-\eta},
\qquad \eta>0,
\end{aligned}
\label{eq:mw-bound-statement}
\end{equation}
where $C$ and $\eta$ are independent of $r$ and of the probe irrep $\Gamma$. The bound therefore rules out SWSSB induced by the local decoherence considered here. Earlier work on $\mathrm{Sp}(N)$ rotors on the honeycomb lattice established exponential decay in the fundamental probe channel at sufficiently large $N$~\cite{Sarma2026ThresholdFree}. The present bound extends the absence of SWSSB to all nontrivial probe irreps for any compact connected Lie group $G$, as well as to generic two-dimensional lattices and local noise models.

To establish the bound, we relate the fidelity correlator to the error probability of a decoder, i.e., a measurement that detects the inserted probe charges. Consider a two-outcome measurement that assigns outcome $0$ to $\rho$ and outcome $1$ to $\sigma_\Gamma$. The decoder makes an error when it reports $1$ on $\rho$ or $0$ on $\sigma_\Gamma$, with probabilities $\alpha$ and $\beta$, respectively. Monotonicity of fidelity under measurement~\cite{Sarma2026ThresholdFree} bounds the quantum fidelity of the two states by the classical fidelity of the measurement outcomes,
\begin{equation}
\begin{aligned}
F_\Gamma(x,y)
&\le\sqrt{(1-\alpha)\beta}
+\sqrt{\alpha(1-\beta)}\\
&\le2\sqrt{P_{\mathrm{err}}},
\qquad
P_{\mathrm{err}}\equiv\max\{\alpha,\beta\}.
\end{aligned}
\label{eq:fidelity-error-bound}
\end{equation}
In the rest of this section, we construct a measurement whose error probability $P_{\mathrm{err}}$ vanishes as a power law of $r$, in three steps. We first design a charge measurement on a region centered at $x$ and excluding $y$, with a ``soft'' boundary. We then show that its error probability is bounded by the fluctuations of the measured charge. In two dimensions, a smooth boundary makes these fluctuations vanish logarithmically with the radius of the region. Finally, we combine independent measurements on such regions at successive length scales to obtain the desired power-law bound Eq.~\eqref{eq:intro-bound}.

\subsection{Single Measurement}

We now construct a measurement that detects an extra nontrivial irrep in a disk region centered at $x$ and excluding $y$, while suppressing errors caused by local noise. We give the region a soft boundary by introducing weights $t_i$, with $t_x=1$ and $t_y=0$, which interpolate smoothly between $x$ and $y$. For $g\in G$, choose a generator $H(g)$ such that $g=e^{iH(g)}$, with a uniformly bounded Lie-algebra norm and a conjugation-covariant convention in the group averages below:
\begin{equation}
\|H(g)\|_{\mathfrak g}\le c_G,
\qquad
H(hgh^{-1}) = h H(g) h^{-1}.
\label{eq:bounded-log}
\end{equation}
Here the norm is defined by the fixed invariant inner product on the Lie algebra, and plays the role of the rotation angle in $\mathrm{SU}(2)$. Let $H_i(g)$ be the corresponding on-site generator. We define the spatially varying rotation
\begin{equation}
\begin{aligned}
V_t(g)&=\exp\!\left[i\bigl(H_t(g)-\langle H_t(g)\rangle_\rho\bigr)\right],\\
H_t(g)&=\sum_i t_iH_i(g).
\end{aligned}
\label{eq:soft-rotation}
\end{equation}
The subtraction removes the background charge expectation. For $G=\mathrm{SU}(2)$, $\langle H_t(g)\rangle_\rho$ vanishes by rotational symmetry of $\rho$. We design a two-outcome measurement with Kraus operators
\begin{equation}
\begin{aligned}
A_t&=\int_G\dd g\,V_t(g),\\
M_{0,t}&=A_t,
\qquad M_{1,t}=\sqrt{I-A_t^\dagger A_t}.
\end{aligned}
\label{eq:soft-measurement}
\end{equation}
Since $A_t$ is an average of unitaries, $\|A_t\|\le1$, and the Kraus operators satisfy the completeness relation. If $t_i$ is one inside a region and zero outside, and the background charge expectation vanishes, $A_t$ reduces to the projector onto the singlet sector of that region. The Kraus operators commute with the global symmetry, since
\begin{equation}
\begin{aligned}
\mathcal U(h)A_t\mathcal U(h)^\dagger
&=\int_G\dd g\,V_t(hgh^{-1})\\
&=\int_G\dd g\,V_t(g)=A_t.
\end{aligned}
\label{eq:measurement-symmetry}
\end{equation}
Our measurement therefore preserves the strong symmetry of the state.

The decoder then reports $\rho$ upon outcome 0 and $\sigma_\Gamma$ upon outcome 1. Equivalently, the decoder implements the measurement channel
\begin{equation}
    \begin{aligned}
        \mathcal M_t(\cdot)={}&M_{0,t}(\cdot)M_{0,t}^\dagger\otimes\ket{0}\bra{0}\\
&+M_{1,t}(\cdot)M_{1,t}^\dagger\otimes\ket{1}\bra{1},
    \end{aligned}
    \label{eq:measurement-channel}
\end{equation}
where $\ket{0}$ and $\ket{1}$ are the states of a classical register that records the outcome. Outcome 0 occurs with probability $\langle A_t^\dagger A_t \rangle$ in the measured state, so the error probabilities on $\rho$ and $\sigma_\Gamma$ are  
\begin{equation}
\alpha_t=1-\langle A_t^\dagger A_t\rangle_\rho,
\qquad
\beta_t=\langle A_t^\dagger A_t\rangle_{\sigma_\Gamma}.
\label{eq:measurement-errors}
\end{equation}
We now show that both are bounded by the fluctuations of the charge $H_t(g)$ in $\rho$. Using $|e^{iu}-1|^2\le u^2$, we obtain
\begin{equation}
\left\langle[V_t(g)-I]^\dagger[V_t(g)-I]\right\rangle_\rho
\le\Var_\rho\!\bigl(H_t(g)\bigr).
\label{eq:rotation-error}
\end{equation}
Consequently,
\begin{equation}
\begin{aligned}
\alpha_t
&\le2\bigl[1- {\rm Re}\langle A_t\rangle_\rho\bigr]\\
&=\int_G\dd g\,
\left\langle[V_t(g)-I]^\dagger[V_t(g)-I]\right\rangle_\rho\\
&\le\int_G\dd g\,\Var_\rho\!\bigl(H_t(g)\bigr).
\end{aligned}
\label{eq:alpha-bound}
\end{equation}
The first inequality follows from the positivity of $\langle(I-A_t)^\dagger(I-A_t)\rangle_\rho$. Similarly,
\begin{equation}
\begin{aligned}
\beta_t
&=\int_G\dd g\,\dd h\sum_{a,b}
\left\langle
(K^\Gamma_{ab;xy})^\dagger
V_t(h)^\dagger V_t(g)K^\Gamma_{ab;xy}
\right\rangle_\rho\\
&=\int_G\dd g\,\dd h\,
\frac{\chi_\Gamma(h^{-1}g)}{d_\Gamma}
\left\langle V_t(h)^\dagger V_t(g)\right\rangle_\rho\\
&=\int_G\dd g\,\dd h\,
\frac{\chi_\Gamma(h^{-1}g)}{d_\Gamma}\\
&\hspace{1.3cm}\times
\left\langle[V_t(h)-I]^\dagger[V_t(g)-I]\right\rangle_\rho\\
&\le\int_G\dd g\,\Var_\rho\!\bigl(H_t(g)\bigr),
\end{aligned}
\label{eq:beta-bound}
\end{equation}
where $\chi_\Gamma(g)=\tr D^\Gamma(g)$. The second equality follows from Eq.~\eqref{eq:insertion-kraus}: since $t_x=1$ and $t_y=0$, the rotation acts on the probe charge at $x$ but not on its partner at $y$. The third equality uses the vanishing group average of the character of a nontrivial irrep: terms containing only one rotation, or neither rotation, integrate to zero. The last inequality follows from the Cauchy-Schwarz inequality, Eq.~\eqref{eq:rotation-error}, and $|\chi_\Gamma(g)|\le d_\Gamma$. Both error probabilities are therefore bounded by the fluctuations of the charge $H_t(g)$ in $\rho$, independently of the probe irrep $\Gamma$.

We next show that these fluctuations can be made small by making $t_i$ smooth. For a given $g$, we write $H_i=H_i(g)$ and $H_t=H_t(g)$, and let
\begin{equation}
C_{ij}=\langle H_iH_j\rangle_\rho
-\langle H_i\rangle_\rho\langle H_j\rangle_\rho
\label{eq:charge-covariance}
\end{equation}
be the connected charge correlator. Since the noisy state has exactly zero total charge, $\sum_jC_{ij}=0$, which gives
\begin{equation}
\begin{aligned}
\Var_\rho(H_t)
&=\sum_{i,j}t_it_jC_{ij}\\
&=-\frac12\sum_{i,j}C_{ij}(t_i-t_j)^2.
\end{aligned}
\label{eq:variance-identity}
\end{equation}
The assumed bound on local charge fluctuations and the bounded norm in Eq.~\eqref{eq:bounded-log} give $|C_{ij}|\le c_G^2C_0$ by the Cauchy-Schwarz inequality, where the constant $c_G$ is independent of $g$. Moreover, the noise acts on a product state and its light cone has radius $\ell$, so two sites farther apart than $2\ell$ are uncorrelated and $C_{ij}=0$ identically. For each remaining pair, we choose a nearest-neighbor path $\gamma_{ij}$ connecting $i,j$ with at most $2\ell$ bonds. By the Cauchy-Schwarz inequality,
\begin{equation}
(t_i-t_j)^2
\le2\ell\sum_{\langle uv\rangle\in\gamma_{ij}}(t_u-t_v)^2.
\label{eq:path-bound}
\end{equation}
Each bond belongs to only a bounded number of these short paths. Combining these estimates gives
\begin{equation}
\Var_\rho(H_t)\le K_GE[t],
\qquad
E[t]=\sum_{\langle ij\rangle}(t_i-t_j)^2,
\label{eq:gradient-bound}
\end{equation}
where $K_G$ depends on $C_0$ and the circuit range of the noise channel, but not on the size of the measured region, i.e., the region where $t_i\neq0$. By Eqs.~\eqref{eq:alpha-bound} and \eqref{eq:beta-bound}, both error probabilities are therefore controlled by the gradient of the weights,
\begin{equation}
P_{\mathrm{err}}=\max\{\alpha_t,\beta_t\}\le K_GE[t].
\label{eq:error-gradient-bound}
\end{equation}
Physically, a slowly varying group rotation is insensitive to the local noise, which moves charge only over short distances, and detects, with high accuracy, the pair of probe charges at large separation.

In two dimensions, we can suppress the error by choosing a smooth weight centered at $x$. Choose inner and outer radii $a,R$, with $R\le r$, and write $s_i=|i-x|$. We take
\begin{equation}
t_i=\begin{cases}
1,&s_i\le a,\\[2pt]
\displaystyle\frac{\log(R/s_i)}{\log(R/a)},&a<s_i<R,\\[6pt]
0,&s_i\ge R.
\end{cases}
\label{eq:log-profile}
\end{equation}
The gradient cost on a regular two-dimensional lattice satisfies
\begin{equation}
E[t]\lesssim\int_a^R s\,\dd s
\left[\frac{1}{s\log(R/a)}\right]^2
=\frac{1}{\log(R/a)}.
\label{eq:log-gradient}
\end{equation}
By Eq.~\eqref{eq:error-gradient-bound}, both error probabilities are therefore bounded by
\begin{equation}
P_{\mathrm{err}}
\lesssim\frac{K_G}{\log(R/a)}.
\label{eq:log-error}
\end{equation}
Choosing $R\simeq r$ makes the error of this measurement vanish logarithmically with the distance between $x$ and $y$. The fidelity-error relation in Eq.~\eqref{eq:fidelity-error-bound} then gives $F_\Gamma(x,y)\lesssim\sqrt{K_G/\log(r/a)}$.

\begin{figure}[t]
\centering
\includegraphics[width=\columnwidth]{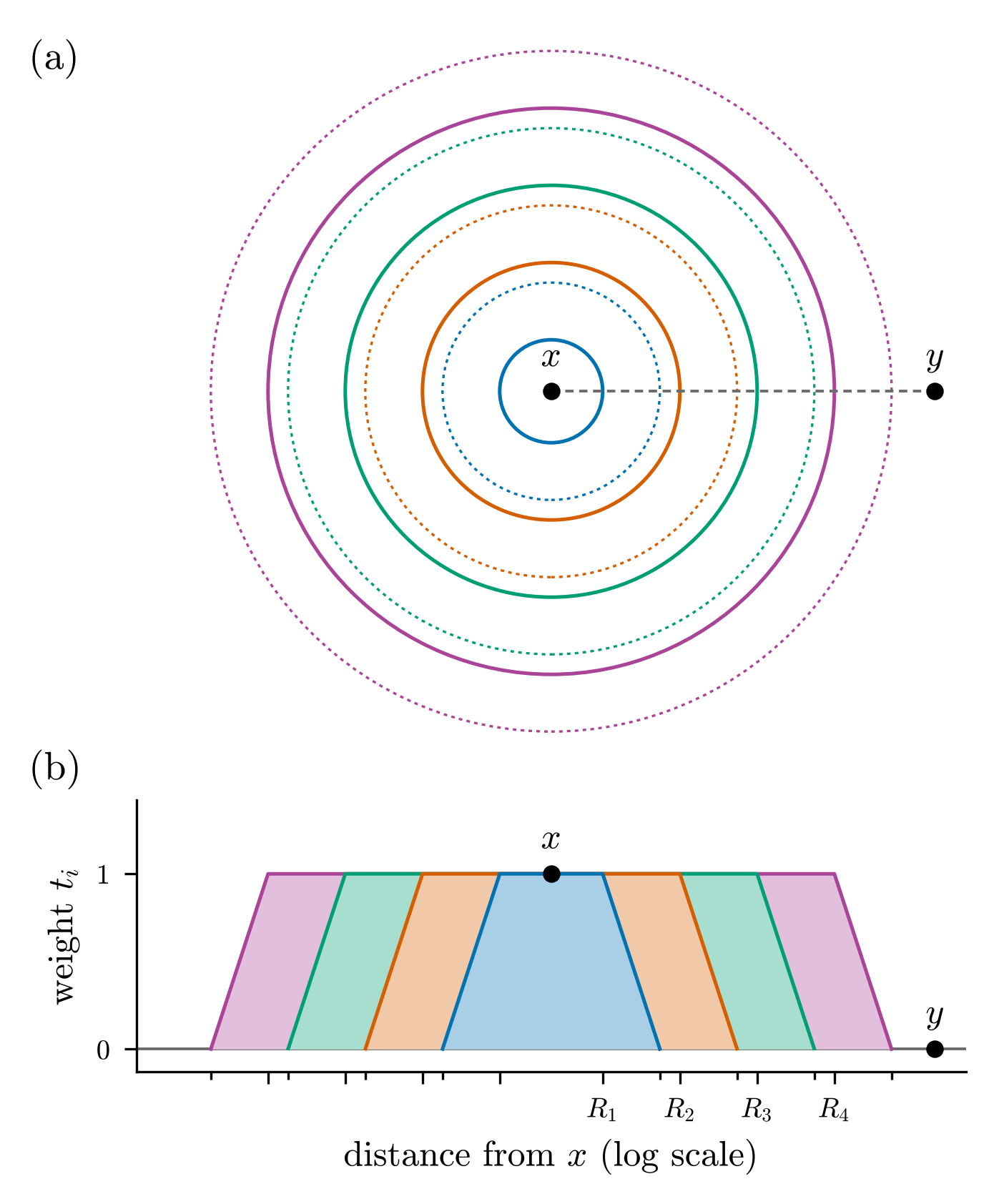}
\caption{Successive charge measurements around $x$. (a) The $k$th measurement uses a smooth rotation whose weight is one inside the radius $R_k$ (solid circles) and vanishes beyond $bR_k$ (dotted circles), with $R_{k+1}=2bR_k$. Each measurement is shown in a different color, and all regions exclude $y$. Radial distances are drawn on a logarithmic scale. (b) The weights $t_i$ along the line through $x$ and $y$. The logarithmic profile of Eq.~\eqref{eq:log-profile} is a linear ramp on this scale.}
\label{fig:measurements}
\end{figure}

\subsection{Repeated Independent Measurements}

One can further improve the logarithmic bound by performing multiple repeated charge measurements at successive length scales (Fig.~\ref{fig:measurements}). We choose the $k$-th annulus to have inner radius $R_k$ and outer radius $bR_k<r$, with a fixed ratio $b>1$. We use the same logarithmic profile as in Eq.~\eqref{eq:log-profile}, replacing $a,R$ by $R_k,bR_k$, and denote the resulting Kraus operators by $M_{0,k}$ and $M_{1,k}$. Each measurement satisfies
\begin{equation}
P_{\mathrm{err},k}\lesssim\frac{K_G}{\log b}.
\label{eq:annulus-error}
\end{equation}
Since $K_G$ is a constant, we can choose a sufficiently large $b$, with $\log b\gtrsim16K_G$, which makes every error probability at most $1/16$, a value chosen for convenience. We choose the sequence of annuli such that successive annuli are separated by more than twice the range of the noise circuit,
\begin{equation}
R_{k+1}-bR_k>2\ell.
\label{eq:annulus-separation}
\end{equation}
We apply the measurements in order of increasing radius, or equivalently increasing $k$.

We now show that their outcomes are independent under either hypothesis, namely $\rho$ or $\sigma_\Gamma$. We use the total charge being zero to write, on the global singlet sector,
\begin{equation}
V_{t^{(k)}}(g)
=\exp\!\left[-i\sum_i(1-t_i^{(k)})
\bigl(H_i(g)-\langle H_i(g)\rangle_\rho\bigr)\right].
\label{eq:exterior-rotation}
\end{equation}
The $k$th rotation, and therefore the $k$th measurement channel, can be represented entirely on sites outside radius $R_k$. On the other hand, all earlier measurements are supported inside radius $bR_{k-1}$. The separation condition in Eq.~\eqref{eq:annulus-separation} ensures that these two regions have disjoint backward light cones under the noise circuit. Since the initial state $\ket{\Psi_0}$ is a product state, the outcome of the $k$th measurement is independent of the joint outcomes of all earlier measurements in $\rho$. For $\sigma_\Gamma$, although a singlet pair correlates $x,y$, we show in Appendix~\ref{app:independence} that the conclusion nevertheless holds. Applying this argument successively shows that the joint probability of the outcomes, with the underlying state being $\omega$, factorizes:
\begin{equation}
P_\omega(z_1,\ldots,z_m)
=\prod_{k=1}^mP_{\omega,k}(z_k),
\qquad \omega\in\{\rho,\sigma_\Gamma\},
\label{eq:record-factorization}
\end{equation}
where $z_k\in\{0,1\}$ is the outcome of the $k$th measurement and $P_{\omega,k}$ is its probability distribution in the state $\omega$.

We now combine the independent charge measurements to bound the fidelity between $\rho$ and $\sigma_\Gamma$. On a single copy of the system in either state, the sequence of measurements gives $m$ binary decisions, each with error probability at most $1/16$. We then perform a majority vote to determine the state. An error requires at least half the decisions to be wrong. A union bound over subsets of wrong decisions gives
\begin{equation}
\begin{aligned}
P_{\mathrm{err}}^{\mathrm{maj}}
&\le\binom{m}{\lceil m/2\rceil}
\left(\frac1{16}\right)^{\lceil m/2\rceil}\\
&\le2^m\left(\frac1{16}\right)^{m/2}
=2^{-m}.
\end{aligned}
\label{eq:majority-error}
\end{equation}
Here $\lceil m/2\rceil$ means the smallest integer greater than or equal to $m/2$. $P_{\mathrm{err}}^{\mathrm{maj}}$ bounds the error under either hypothesis. Applying the fidelity-error relation in Eq.~\eqref{eq:fidelity-error-bound} to the final binary decision gives
\begin{equation}
F_\Gamma(x,y)
\le2\sqrt{P_{\mathrm{err}}^{\mathrm{maj}}}
\le2^{1-m/2}.
\label{eq:fidelity-many-measurements}
\end{equation}
To count the independent annuli, choose $R_{k+1}=2bR_k$, with a fixed $R_1>\max\{a,2\ell\}$. This satisfies Eq.~\eqref{eq:annulus-separation}, since $R_{k+1}-bR_k=bR_k>2\ell$. Taking as many annuli as possible while keeping $bR_m<r$ gives
\begin{equation}
m=\frac{\log(r/a)}{\log(2b)}+O(1).
\label{eq:annulus-count}
\end{equation}
Namely, the number of independent annuli grows logarithmically with the charge separation. Together, these estimates give the power-law bound
\begin{equation}
F_\Gamma(x,y)\le C\,r^{-\eta},
\qquad \eta=\frac{\log2}{2\log(2b)}>0,
\label{eq:power-law-bound}
\end{equation}
where $C$ is independent of $r$ and of $\Gamma$, and $\eta$ is of order $1/K_G$ at strong noise, according to the discussion below Eq.~\eqref{eq:annulus-error}. The argument applies to every nontrivial irrep $\Gamma$, without a restriction on its dimension. It also provides an operational decoder for the singlet-pair insertion: successive softened charge measurements followed by majority vote distinguish $\rho$ from $\sigma_\Gamma$ with an error that vanishes algebraically with separation.

In one spatial dimension, the same argument gives an exponential bound. Choose a nested sequence of intervals centered at $x$ and excluding $y$, within each of which the weight decreases linearly from one to zero across a fixed width $w$ at either end. The gradient cost in Eq.~\eqref{eq:gradient-bound} satisfies $E[t^{(k)}]\le2/w$, bounding the error of the $k$th measurement by
\begin{equation}
P_{\mathrm{err},k}\le\frac{2K_G}{w}.
\label{eq:one-dimensional-error}
\end{equation}
A sufficiently large, fixed $w$ therefore makes each error probability at most $1/16$. Separating successive boundary regions by a fixed distance greater than $2\ell$ gives a number of independent measurements proportional to $r$. The same majority-vote decoder and fidelity-error bound then give
\begin{equation}
F_\Gamma(x,y)\le C'e^{-r/\xi},
\label{eq:one-dimensional-bound}
\end{equation}
where $C'$ and $\xi$ are independent of $r$ and of $\Gamma$. Thus, under the same assumptions on the noise, the fidelity correlator in one dimension decays at least exponentially. For the noise in Eq.~\eqref{eq:local-noise}, this agrees with the exact exponential decay found in Ref.~\cite{Sala2026FusionTree}.
\section{Renormalization-group} 
\label{sec:rg}

The bound in Sec.~\ref{sec:mw} excludes true SWSSB long-range order for connected continuous symmetries in two dimensions, but leaves open whether local decoherence can produce a phase with algebraic fidelity correlations. For $\mathrm U(1)$ symmetry, stat-mech mappings and RG calculations support such a phase, with numerical evidence for the corresponding transition~\cite{Temkin2025ChargeInformed,Hauser2026Hydrodynamics,sarma2026strongtoweakspontaneoussymmetrybreaking}. However, the bound applies equally to Abelian symmetries such as $\mathrm U(1)$ and non-Abelian continuous symmetries. It misses one key piece of information: it does not take into account the interactions between non-Abelian spin waves, as each smooth rotation in the measurement [Eq.~\eqref{eq:soft-rotation}] is about a single axis. In equilibrium, the Mermin-Wagner bound also allows algebraic correlations~\cite{MerminWagner1966,McBryanSpencer1977}, while for a non-Abelian symmetry the interactions between spin waves drive the two-dimensional nonlinear sigma model toward strong coupling~\cite{Polyakov1975,BrezinZinnJustin1976}. This raises the question of whether a non-Abelian symmetry imposes a stronger constraint on local decoherence. We address this question using an RG study of $\mathrm{SU}(2)$ rotors subject to local noise that inserts spin-$\tfrac12$ singlet pairs on neighboring sites. Our argument suggests that the interactions drive a crossover to exponential decay of the fidelity correlator at sufficiently large distance.

We consider a two-dimensional lattice and denote by $\Phi^{1/2}_{ij}$ the spin-$\tfrac12$ singlet-pair insertion channel defined in Eq.~\eqref{eq:probe-channel}. For convenience, the noise is generated by the local Lindbladian $\mathcal L=\sum_{\langle ij\rangle}(\Phi^{1/2}_{ij}-\id)$, where $\id$ is the identity channel. We parametrize the noise strength by the decoherence time $\tau$:
\begin{equation}
\begin{aligned}
\mathcal E_\tau
&=\prod_{\langle ij\rangle}e^{\tau(\Phi^{1/2}_{ij}-\id)},\\
\rho&=\mathcal E_\tau(\ket{\Psi_0}\bra{\Psi_0}).
\end{aligned}
\label{eq:lindblad-noise}
\end{equation}
On each bond, this noise is a mixture of the pair insertions in Eq.~\eqref{eq:local-noise}. It is therefore strongly symmetric, with mean-square charge $\langle\mathbf J_i^2\rangle_\rho=\tfrac34z\tau$ on a lattice with coordination number $z$, and the bound of Sec.~\ref{sec:mw} holds for any finite $\tau$. To express the noisy state in the group basis, let $\mathbf g=\{g_i\}$ and $\mathbf h=\{h_i\}$ denote the ket and bra configurations, and define their relative orientations by $u_i=g_ih_i^{-1}$. Using the form of $\Phi^{1/2}_{ij}$, we obtain
\begin{equation}
\begin{aligned}
\langle\mathbf g|\rho|\mathbf h\rangle&=W_\tau(\mathbf u),\\
W_\tau(\mathbf u)
&=\exp\!\left[\tau\sum_{\langle ij\rangle}
\left(\frac{\chi_{1/2}(u_i^{-1}u_j)}{2}-1\right)\right],
\end{aligned}
\label{eq:noisy-matrix-element}
\end{equation}
where $\chi_{1/2}(u)=\tr D^{1/2}(u)$ is the fundamental character of $\mathrm{SU}(2)$. Increasing $\tau$ suppresses matrix elements for which neighboring relative orientations differ, so $\mathbf u$ varies slowly in space at large $\tau$, where the field theory below is controlled.

\subsection{Replicated nonlinear sigma model}
\label{sec:replica-nlsm}

To study the long-distance behavior of the fidelity correlator, we use the R\'enyi-1 correlator~\cite{pengfei,Weinstein2025Renyi1},
\begin{equation}
R_1^\Gamma(x,y)
=\Tr\!\left[\sqrt\rho\,\Phi^\Gamma_{xy}(\sqrt\rho)\right].
\label{eq:renyi-one}
\end{equation}
It is related to the fidelity correlator by~\cite{Weinstein2025Renyi1,Sala2026FusionTree}
\begin{equation}
R_1^\Gamma(x,y)\le F_\Gamma(x,y)
\le\min\!\left\{1,\sqrt{d_\Gamma R_1^\Gamma(x,y)}\right\}.
\label{eq:fidelity-renyi1-bounds}
\end{equation}
Thus an exponential bound on $R_1^\Gamma$ also implies exponential decay of the fidelity correlator.

To obtain a stat-mech representation of $R_1^\Gamma$, we first consider an even integer $Q$ and define a replica generalization:
\begin{equation}
\begin{aligned}
C_Q^\Gamma(x,y)
&=\frac{\Tr\!\left[\rho^{Q/2}\Phi^\Gamma_{xy}(\rho^{Q/2})\right]}{Z_Q},\\
Z_Q&=\Tr\rho^Q.
\end{aligned}
\label{eq:replica-correlator}
\end{equation}
Each factor of $\rho^{Q/2}$ contains $Q/2$ copies of the density matrix, and the continuation $Q\to1$ recovers the R\'enyi-1 correlator. Using $W_\tau$ in Eq.~\eqref{eq:noisy-matrix-element}, we can write the replicated partition function as
\begin{equation}
\begin{aligned}
Z_Q&=\int\prod_{\alpha=1}^Q\prod_i\dd g_i^{(\alpha)}\,
\prod_{\alpha=1}^QW_\tau(\mathbf u^{(\alpha)}),\\
u_i^{(\alpha)}&=g_i^{(\alpha)}(g_i^{(\alpha+1)})^{-1},
\qquad g_i^{(Q+1)}=g_i^{(1)}.
\end{aligned}
\label{eq:replica-partition-g}
\end{equation}
Here $g_i^{(\alpha)}\in\mathrm{SU}(2)$ is the group variable at site $i$ in replica $\alpha$, and $\mathbf u^{(\alpha)}=\{u_i^{(\alpha)}\}$. The trace joins the replicas cyclically, while each factor $W_\tau$ couples the relative orientations on neighboring lattice sites. The numerator in Eq.~\eqref{eq:replica-correlator} has the same weights, with additional insertions at $x$ and $y$. This gives a local two-dimensional stat-mech model.

The relative orientations $u_i^{(\alpha)}$ are constrained by the cyclic identification imposed by the trace:
\begin{equation}
\begin{aligned}
u_i^{(1)}u_i^{(2)}\cdots u_i^{(Q)}
&=g_i^{(1)}(g_i^{(2)})^{-1}g_i^{(2)}(g_i^{(3)})^{-1}\cdots
g_i^{(Q)}(g_i^{(1)})^{-1}\\
&=I.
\end{aligned}
\label{eq:replica-constraint}
\end{equation}
Changing variables from $g_i^{(\alpha)}$ to $u_i^{(\alpha)}$ and using the normalized Haar measure therefore gives
\begin{equation}
\begin{aligned}
Z_Q&=\int\prod_{\alpha=1}^Q\prod_i\dd u_i^{(\alpha)}\,
\prod_i\delta_G(u_i^{(1)}u_i^{(2)}\cdots u_i^{(Q)})e^{-S_Q},\\
S_Q&=\tau\sum_{\alpha=1}^Q\sum_{\langle ij\rangle}
\left[1-\frac12\chi_{1/2}\!\left((u_i^{(\alpha)})^{-1}u_j^{(\alpha)}\right)\right].
\end{aligned}
\label{eq:replica-lattice-action}
\end{equation}
Each replica has a ferromagnetic interaction that favors alignment of neighboring $u_i^{(\alpha)}$, while the local constraint in Eq.~\eqref{eq:replica-constraint} couples the different replicas. At large $\tau$, the $u_i^{(\alpha)}$ vary slowly in space, and we replace them by smooth fields $u^{(\alpha)}(\mathbf r)\in\mathrm{SU}(2)$. Expanding the bond interaction to leading order in spatial gradients gives
\begin{equation}
\begin{aligned}
S_Q^{\mathrm{cont}}
&=\frac{K_0}{2}\int\dd^2\mathbf r\,
\sum_{\alpha=1}^Q\sum_{\mu=1}^2
\tr\!\left[(\partial_\mu u^{(\alpha)})^\dagger\partial_\mu u^{(\alpha)}\right],\\
u^{(1)}(\mathbf r)&\cdots u^{(Q)}(\mathbf r)=I.
\end{aligned}
\label{eq:continuum-u-action}
\end{equation}
Here $\tr$ is the trace in the fundamental representation, and $K_0\propto\tau$ is the bare stiffness, with $K_0=\tau/2$ on the square lattice. This is the nonlinear sigma model we focus on hereafter. Strong decoherence gives a large $K_0$, i.e., weak coupling, which is the starting point for a perturbative RG treatment.

\subsection{Renormalization-group flow}
\label{sec:rg-flow}

We now ask whether the interactions between spin waves reduce the stiffness at long distances, as in the equilibrium nonlinear sigma model. In the replicated model, the stiffness is a matrix in replica space. We show that its average flows toward strong coupling, and discuss the effective stiffness seen by the fidelity correlator in Sec.~\ref{sec:fidelity-consequences}. To retain the constraint in Eq.~\eqref{eq:replica-constraint} throughout the RG calculation, we use the parametrization $u^{(\alpha)}=g^{(\alpha)}(g^{(\alpha+1)})^{-1}$. A common right rotation $g^{(\alpha)}(\mathbf r)\mapsto g^{(\alpha)}(\mathbf r)h(\mathbf r)$ leaves every $u^{(\alpha)}$ unchanged, which we use to fix $g^{(Q)}=I$. The continuum action can then be written in terms of the remaining $Q-1$ group fields as
\begin{equation}
\begin{aligned}
S_Q[g]=-\int\dd^2\mathbf r\sum_{\mu=1}^2
\sum_{\alpha,\beta=1}^{Q-1}K_{\alpha\beta}\,
\tr\!\Big[&(g^{(\alpha)})^{-1}\partial_\mu g^{(\alpha)}\\[-2pt]
&\times(g^{(\beta)})^{-1}\partial_\mu g^{(\beta)}\Big],
\end{aligned}
\label{eq:coupled-pcm-action}
\end{equation}
with the bare stiffness matrix
\begin{equation}
K_{\alpha\beta}(0)=\frac{K_0}{2}
\left(2\delta_{\alpha\beta}
-\delta_{\alpha,\beta+1}-\delta_{\alpha,\beta-1}\right).
\label{eq:bare-stiffness-matrix}
\end{equation}
The indices in this $(Q-1)\times(Q-1)$ matrix run from $1$ to $Q-1$ without periodic identification, and the $Q$th field has been fixed to the identity. In this form, the replicated model is a nonlinear sigma model on the group manifold $\mathrm{SU}(2)^{Q-1}$, whose metric is given by the stiffness matrix $K$. In general, RG can modify the form of matrix $K$ and generate couplings between all replicas.

We define the RG scale $s=\log(R/a)$, where $R$ is the running length scale. At each RG step, we integrate out short-wavelength fluctuations of $g^{(\alpha)}$ around fixed, slowly varying backgrounds. Their interactions renormalize the gradient energy, giving the one-loop equation~\cite{Friedan1980,Delduc2021RG}
\begin{equation}
\frac{\dd K}{\dd s}=-\frac{1}{2\pi}\mathcal R[K],
\label{eq:matrix-rg-flow}
\end{equation}
where $\mathcal R[K]$ is the Ricci tensor of this metric, written as a matrix in replica indices. This follows from the standard background-field calculation for coupled principal chiral models, and the explicit matrix expression is given in Appendix~\ref{app:rg}.

To see whether interactions between spin waves reduce the stiffness, it is natural to first follow the ``overall strength'' of the coupling, which also allows us to keep track of the matrix flow with a single parameter. We introduce an average stiffness, defined as a normalized geometric mean of the eigenvalues of the stiffness matrix:
\begin{equation}
\KavQ(s)=K_0
\left[\frac{\det K(s)}{\det K(0)}\right]^{1/(Q-1)}.
\label{eq:average-stiffness}
\end{equation}
Thus $\KavQ(0)=K_0$. The matrix flow in Eq.~\eqref{eq:matrix-rg-flow} gives
\begin{equation}
\begin{aligned}
\frac{\dd\log\KavQ}{\dd s}
&=\frac{1}{Q-1}\Tr\!\left(K^{-1}\frac{\dd K}{\dd s}\right)\\
&=-\frac{\Tr(K^{-1}\mathcal R)}{2\pi(Q-1)},
\end{aligned}
\label{eq:average-log-flow}
\end{equation}
where the trace is over replica indices. Evaluating this expression at the starting point of the flow yields
\begin{equation}
\left.\frac{\dd\KavQ}{\dd s}\right|_{s=0}
=-\frac{2Q-1}{6\pi Q}
\xrightarrow{Q\to1}-\frac{1}{6\pi}.
\label{eq:initial-average-flow}
\end{equation}
Therefore, interactions between spin waves initially reduce the average stiffness, including in the replica limit $Q\to1$.

We next ask whether this decrease continues along the flow. In contrast to the usual nonlinear sigma model, which has a single stiffness, here the flow of the average stiffness depends on the whole matrix $K(s)$, so the initial slope alone does not determine the later flow. We therefore examine the second derivative of the average stiffness at any scale $s$ where the one-loop RG applies:
\begin{equation}
\begin{aligned}
\frac{1}{\KavQ}\frac{\dd^2\KavQ}{\dd s^2}
={}&\frac{1}{4\pi^2}
\left(\frac{\Tr(K^{-1}\mathcal R)}{Q-1}\right)^2\\
&-\frac{\Tr[(K^{-1}\mathcal R)^2]}{4\pi^2(Q-1)}\\
&-\frac{1}{2\pi(Q-1)}
\Tr\!\left(K^{-1}\frac{\dd\mathcal R}{\dd s}\right).
\end{aligned}
\label{eq:average-second-derivative}
\end{equation}
For the nonlinear sigma model in Eq.~\eqref{eq:coupled-pcm-action}, the last term vanishes identically for any positive-definite stiffness matrix $K$, as shown in Appendix~\ref{app:rg}. Furthermore, the Cauchy-Schwarz inequality applied to the symmetric matrix $K^{-1/2}\mathcal R K^{-1/2}$ makes the sum of the first two terms nonpositive for every integer $Q>1$. This leads to
\begin{equation}
\frac{\dd^2\KavQ}{\dd s^2}\le0.
\label{eq:average-concavity}
\end{equation}
This concavity is established for every integer $Q>1$, and we assume that it also holds under the replica continuation $Q\to1$. With
\begin{equation}
\Kav(s)=\lim_{Q\to1}\KavQ(s),
\label{eq:continued-average-stiffness}
\end{equation}
concavity [Eq.~\eqref{eq:average-concavity}] and the initial decrease [Eq.~\eqref{eq:initial-average-flow}] imply that the average stiffness keeps decreasing along the one-loop RG flow: 
\begin{equation}
\frac{\dd\Kav}{\dd s}\le-\frac{1}{6\pi},
\qquad
\Kav(s)\le K_0-\frac{s}{6\pi}.
\label{eq:average-stiffness-bound}
\end{equation}
Thus, starting from $K_0\gg1$, the extrapolated average stiffness reaches $\Kav=O(1)$ by a spatial scale $R_*$ satisfying
\begin{equation}
\log(R_*/a)\le6\pi K_0=O(\tau),
\label{eq:strong-coupling-scale}
\end{equation}
after which the weak-coupling expansion is no longer controlled. As $\Kav$ follows the overall strength of the coupling, we expect the whole stiffness matrix $K(s)$ to flow to strong coupling. By analogy with the ordinary two-dimensional principal chiral model, this strong-coupling regime is expected to be a disordered phase with a finite correlation length, also in our decoherence setting~\cite{Polyakov1975,Hasenfratz1990MassGap}.

\subsection{Stiffness seen by the fidelity correlator}
\label{sec:fidelity-consequences}

We now discuss in particular the effective stiffness seen by the fidelity correlator. For $\mathrm{SU}(2)$, we label the probe irrep by $J>0$, with dimension $d_J=2J+1$. At even integer $Q$, the two factors of $\rho^{Q/2}$ in $C_Q^J$ place the probe at two cuts separated by $Q/2$ replicas. Choosing these cuts at replicas $Q$ and $Q/2$, and using the gauge $g^{(Q)}=I$, we have
\begin{equation}
C_Q^J(x,y)=
\left\langle\frac{1}{d_J}
\chi_J\!\left[(g^{(Q/2)}(x))^{-1}g^{(Q/2)}(y)\right]\right\rangle_Q,
\label{eq:probe-character}
\end{equation}
where the average is taken in the replicated stat-mech model. Thus the probe measures correlations of the relative rotation between the two cuts across $Q/2$ replicas, represented in this gauge by $g^{(Q/2)}$.

We determine the stiffness of this field by fixing a smooth rotation $\bm\pi$, with $g^{(Q/2)}=\exp(i\bm\pi\cdot\bm\sigma/2)$, where $\bm\sigma$ are the Pauli matrices. Integrating over the other replica fields in the Gaussian approximation to Eq.~\eqref{eq:coupled-pcm-action}, with the running stiffness matrix $K(s)$ at the scale $s$, gives the dressed gradient energy
\begin{equation}
\begin{aligned}
S_{\mathrm{twist}}
&=\frac{\KprQ(s)}{8}\int\dd^2\mathbf r\,|\nabla\bm\pi|^2,\\
\KprQ(s)&=\frac{4}{(K^{-1}(s))_{Q/2,Q/2}}.
\end{aligned}
\label{eq:probe-stiffness}
\end{equation}
At the bare scale, $\KprQ(0)=8K_0/Q$. Physically, $\KprQ$ is the effective probe stiffness measured by $C_Q^J$, and its replica continuation controls the long-distance scaling of $R_1^J$ [Eq.~\eqref{eq:renyi-one}]. If this stiffness also flows to strong coupling, we expect exponential decay of $R_1^J$. In Appendix~\ref{app:probe}, we evaluate the slope $\dd\KprQ/\dd s|_{s=0}$ at the bare scale for even integer $Q$ from the matrix flow in Eq.~\eqref{eq:matrix-rg-flow}, and continue it to the replica limit $Q\to 1$. We obtain
\begin{equation}
\Kpr(s)=8K_0-\frac{s}{\pi}+O\!\left(\frac{s^2}{K_0}\right),
\label{eq:probe-initial-flow}
\end{equation}
where $\Kpr=\lim_{Q\to1}\KprQ$. Thus the interactions between spin waves reduce the probe stiffness $\Kpr$, at least at the beginning of the flow, when $s/K_0 \ll 1$. Unlike for the average stiffness [Eq.~\eqref{eq:average-concavity}], we currently do not have analytical control of the RG flow for $s/K_0 \sim 1$.

Since the same interactions keep reducing the average stiffness along the flow, we conjecture that the probe stiffness also continues to decrease, and becomes $O(1)$ at a scale $s=O(K_0)$. The R\'enyi-1 correlator then decays as
\begin{equation}
R_1^J(r)\lesssim e^{-r/\xi_J},
\label{eq:renyi-exponential}
\end{equation}
at sufficiently large separation, with a correlation length at most exponentially large in the bare stiffness,
\begin{equation}
\log(\xi_J/a)=O(K_0)=O(\tau).
\label{eq:correlation-length-scale}
\end{equation}
By Eq.~\eqref{eq:fidelity-renyi1-bounds}, we therefore expect the fidelity correlator to decay exponentially even at strong decoherence, as long as the decoherence time $\tau$ is independent of the system size.

\section{Discussion}
\label{sec:conclusion}

In this work, we have shown that local noise cannot induce SWSSB of a continuous symmetry in two dimensions or below. For a product state of rotors subject to a finite number of layers of strongly symmetric local channels, with a finite mean-square charge per site, the fidelity correlator decays at least as a power law of the separation in two dimensions, and at least exponentially in one dimension. For non-Abelian groups such as $\mathrm{SU}(2)$, an RG analysis based on a replica field theory further suggests an exponential decay in two dimensions for any finite decoherence time. Operationally, a pair of probe charges can be detected at any noise rate, with an error that vanishes as their separation grows. For a non-Abelian symmetry, on-site charge measurements fail to detect probe charges of integer spin at any nonzero noise rate~\cite{Sala2026FusionTree}. Our result shows that such charges can nevertheless be detected, by a collective measurement of the charge in a large region, built on a smooth rotation, which is insensitive to local noise.

We expect that the bound can be generalized to other local Hilbert spaces, in particular finite-dimensional ones. The proof relies only on the locality and the symmetry of the noise and on the finite mean-square charge per site in Eq.~\eqref{eq:charge-moment}, and the last condition is satisfied automatically for finite-dimensional Hilbert spaces. For example, consider one spin-$\tfrac12$ per site with $G=\mathrm{SU}(2)$. We start from a product of nearest-neighbor singlet dimers and apply the local noise to obtain $\rho$. Let $\sigma=O\rho\,O^\dagger/\langle O^\dagger O\rangle_\rho$ with $O=\mathbf S_x\cdot\mathbf S_y$, which inserts a pair of spin-$1$ charges at $x$ and $y$, fused to a singlet. The independence of successive measurements can be shown by the same argument as in Appendix~\ref{app:independence}, and one obtains bounds similar to Eqs.~\eqref{eq:power-law-bound} and~\eqref{eq:one-dimensional-bound}.

For non-Abelian symmetries such as $\mathrm{SU}(2)$, our argument for the exponential decay of the fidelity correlator under local decoherence rests on two assumptions. First, we assumed that the average stiffness, which decreases along the one-loop flow for every integer $Q>1$, continues to do so in the replica limit $Q\to1$. Second, for the effective stiffness seen by the fidelity correlator, we obtained only the initial flow, and its eventual flow to strong coupling is a conjecture supported by the continued decrease of the average stiffness. Direct analytic control of the flow of the probe stiffness in the replica limit is an interesting open question, which we leave for future work.

The exponential decay of the fidelity correlator expected for $\mathrm{SU}(2)$ raises a question about explicit decoders. It implies that the optimal measurement distinguishes $\rho$ and $\sigma$ with an error that is exponentially small in the separation~\cite{Helstrom1969Detection,Fuchs1999Distinguishability}, whereas the error of our decoder is only shown to decay as a power law. Can a decoder that uses the fusion of non-Abelian charges more directly~\cite{Sala2026FusionTree} reach an exponentially small error? Such a decoder may also apply to quantum memories based on a topological order enriched by a global symmetry $G$~\cite{Barkeshli2019SET}, where the anyons carry charges of $G$ and each local error inserts a pair of charges fused to a singlet. For $G=\mathrm{Sp}(N)$ with sufficiently large $N$, Ref.~\cite{Sarma2026ThresholdFree} constructed a decoder that recovers the information stored in a toric code on the honeycomb lattice, with electric anyons in the fundamental representation, under incoherent electric noise at any error rate. An exponentially accurate decoder for $\mathrm{SU}(2)$ would suggest that such a threshold-free memory also exists for $G=\mathrm{SU}(2)$, on a general lattice and under a broader class of local symmetric noise. We leave the construction of such a decoder for future work.

Finally, we comment on the relation of our study to monitored quantum dynamics. For a $\mathrm U(1)$ charge, SWSSB in two dimensions can be understood as a spacetime dual of charge sharpening in monitored circuits in one spatial dimension~\cite{Agrawal2022ChargeSharpening}: both are described by the same replica field theory, with a Kosterlitz-Thouless transition~\cite{Barratt2022ChargeSharpening,Hauser2026Hydrodynamics}. For $\mathrm{SU}(2)$, monitored circuits in one dimension have been studied with a focus on the learning, or ``sharpening,'' of the total spin~\cite{Majidy2023SpinSharpening,Ma2026NonAbelianLearning}. There the spin-learning transition has dynamical exponent $2$, so space and time scale differently~\cite{Ma2026NonAbelianLearning}. It therefore does not seem to be directly related to mixed-state transitions in two dimensions such as SWSSB. Clarifying the relation between the two problems is an interesting direction for future work.

{\it Acknowledgment:} The authors are supported by Simons Foundation International, through the Simons Investigator program. R.M. was also supported in part by NSF Grant No. PHY-2309135 and the Mitchel Postdoctoral Scholar Career Development Fund. OpenAI's GPT-6 Astra was used interactively to help refine the proof technique, perform the matrix calculations in the appendix, and find useful results from prior literature. The authors independently verified the results and take full responsibility for them.

\bibliography{references}

\appendix
\section{Independence of successive charge measurements}
\label{app:independence}

In this appendix, we establish the independence of the successive measurement outcomes used in Sec.~\ref{sec:mw}. The key step is to represent each measurement outside its inner radius by using the zero total charge. The earlier measurements and this exterior representation then have disjoint backward light cones. For the singlet-pair state, an additional group average removes the correlations carried by the inserted pair from these symmetry-preserving measurement probabilities.

We first specify the rotation convention in Eq.~\eqref{eq:bounded-log}. Using a fixed invariant inner product on the Lie algebra, choose a shortest rotation from the identity to $g$,
\begin{equation}
g=e^{iH(g)},\qquad \|H(g)\|_{\mathfrak g}\le c_G.
\label{eq:app-bounded-log}
\end{equation}
We use the conjugation-covariant convention of Eq.~\eqref{eq:bounded-log} in the Haar integrals. For example, for $G=\mathrm{SU}(2)$, we may write
\begin{equation}
\begin{aligned}
g&=e^{i\theta\mathbf n\cdot\bm\sigma/2},\\
H(g)&=\frac{\theta}{2}\mathbf n\cdot\bm\sigma,
\qquad 0\le\theta\le2\pi,
\end{aligned}
\label{eq:su2-log}
\end{equation}
where $\mathbf n$ is a unit vector. The corresponding rotor charge is $H_i(g)=\theta\mathbf n\cdot\mathbf J_i$.

Let $P_0$ be the projector onto the global singlet sector. Both $\rho$ and $\sigma_\Gamma$ are supported in this sector, and the measurement Kraus operators preserve it by Eq.~\eqref{eq:measurement-symmetry}. Since $\sum_iH_i(g)P_0=0$ and $\sum_i\langle H_i(g)\rangle_\rho=0$, the $k$th softened rotation obeys
\begin{equation}
\begin{aligned}
V_{t^{(k)}}(g)P_0&=\widehat V_k(g)P_0,\\
\widehat V_k(g)
&=\exp\!\left[-i\sum_i(1-t_i^{(k)})
\bigl(H_i(g)-\langle H_i(g)\rangle_\rho\bigr)\right].
\end{aligned}
\label{eq:exterior-rotation-appendix}
\end{equation}
The operator $\widehat V_k(g)$ acts only outside radius $R_k$. Define the corresponding exterior measurement by
\begin{equation}
\begin{aligned}
\widehat A_k&=\int_G\dd g\,\widehat V_k(g),\\
\widehat M_{0,k}&=\widehat A_k,
\qquad
\widehat M_{1,k}=\sqrt{I-\widehat A_k^\dagger\widehat A_k}.
\end{aligned}
\label{eq:exterior-measurement}
\end{equation}
The original and exterior operators are equal on the global singlet sector:
\begin{equation}
M_{z,k}P_0=\widehat M_{z,k}P_0,
\qquad z=0,1.
\label{eq:equivalent-measurements}
\end{equation}
For $z=1$, this follows by taking the positive square root within the singlet sector. Thus either representation gives the same conditional measurement on both states, including after any earlier outcomes.

For $k\ge2$, let $A$ be the region inside radius $bR_{k-1}$ and $B$ the region outside radius $R_k$. The two regions are separated by more than $2\ell$, as required by Eq.~\eqref{eq:annulus-separation}. For operators $O_A,O_B$ supported in these regions, respectively, the noise channel can be moved onto the observables by cyclicity of the trace. Their backward light cones are disjoint, so
\begin{equation}
\begin{aligned}
\langle O_AO_B\rangle_\rho
&=\bra{\Psi_0}\mathcal E^\dagger(O_AO_B)\ket{\Psi_0}\\
&=\bra{\Psi_0}\mathcal E^\dagger(O_A)
\mathcal E^\dagger(O_B)\ket{\Psi_0}\\
&=\langle O_A\rangle_\rho\langle O_B\rangle_\rho.
\end{aligned}
\label{eq:separated-expectations}
\end{equation}
The second equality uses the disjoint light cones, and the last uses the fact that the initial state is a product state. This factorization of the expectation value will be used below in this appendix.

All earlier measurements are supported in $A$, while $\widehat M_{z,k}$ is supported in $B$. To keep track of the entire earlier record, define
\begin{equation}
\begin{aligned}
N_A&=M_{z_{k-1},k-1}\cdots M_{z_1,1},\\
E_A&=N_A^\dagger N_A,
\qquad
E_B=\widehat M_{z_k,k}^\dagger\widehat M_{z_k,k}.
\end{aligned}
\label{eq:record-effects}
\end{equation}
The expectation value of $E_A$ gives the probability of the earlier record $(z_1,\ldots,z_{k-1})$, while the expectation value of $E_B$ gives the probability of the $k$th outcome. Using the equivalence of the measurement Kraus operators in  Eq.~\eqref{eq:equivalent-measurements}, we have
\begin{equation}
\begin{aligned}
P_\rho(z_1,\ldots,z_k)
&=\Tr\!\left[E_AE_B\,
\mathcal E(\ket{\Psi_0}\bra{\Psi_0})\right]\\
&=\Tr(E_A\rho)\,\Tr(E_B\rho)\\
&=P_\rho(z_1,\ldots,z_{k-1})P_{\rho,k}(z_k).
\end{aligned}
\label{eq:rho-record-factorization}
\end{equation}
The second line is Eq.~\eqref{eq:separated-expectations} applied to $E_A,E_B$.

We next consider $\sigma_\Gamma$. Recall that the singlet-insertion channel has Kraus operators~\cite{Sala2026FusionTree}
\begin{equation}
\begin{aligned}
K^\Gamma_{ab;xy}
&=\frac{1}{\sqrt{d_\Gamma}}D^\Gamma(g_x^{-1}g_y)_{ab}\\
&=\frac{1}{\sqrt{d_\Gamma}}\sum_m
\bigl(D^\Gamma_{ma;x}\bigr)^\dagger D^\Gamma_{mb;y}.
\end{aligned}
\label{eq:endpoint-kraus}
\end{equation}
Here $D^\Gamma_{ma;x}$ denotes multiplication by $D^\Gamma(g_x)_{ma}$ on the rotor at $x$, and similarly at $y$. The second line expresses each insertion Kraus operator as a sum of products of operators acting at the two endpoints.

Let $\mathcal U_A(h)=\prod_{i\in A}U_i(h)$ rotate region $A$. On an operator supported in $A$, this has the same action as a global rotation. Global rotational invariance of $\rho$ therefore implies
\begin{equation}
\bigl\langle\mathcal U_A(h)O_A\mathcal U_A(h)^\dagger\bigr\rangle_\rho
=\langle O_A\rangle_\rho.
\label{eq:rotation-invariance-A}
\end{equation}
Combining this symmetry with Eq.~\eqref{eq:separated-expectations}, we obtain
\begin{equation}
\begin{aligned}
&\bigl\langle\mathcal U_A(h)O_A\mathcal U_A(h)^\dagger O_B\bigr\rangle_\rho\\
&\quad=\bigl\langle\mathcal U_A(h)O_A\mathcal U_A(h)^\dagger\bigr\rangle_\rho
\langle O_B\rangle_\rho\\
&\quad=\langle O_A\rangle_\rho\langle O_B\rangle_\rho
=\langle O_AO_B\rangle_\rho.
\end{aligned}
\label{eq:independent-rotation}
\end{equation}

We now consider the joint probability of the first $k$ measurements on $\sigma_\Gamma$:
\begin{equation}
\begin{aligned}
&P_{\sigma_\Gamma}(z_1,\ldots,z_k)\\
&=\Tr\!\left[E_AE_B\,\Phi^\Gamma_{xy}(\rho)\right]\\
&=\sum_{a,b}\left\langle
(K^\Gamma_{ab;xy})^\dagger E_AE_BK^\Gamma_{ab;xy}
\right\rangle_\rho\\
&=\int_G\dd h\sum_{a,b}
\left\langle
K^\Gamma_{ab;xy}(h)^\dagger E_AE_BK^\Gamma_{ab;xy}(h)
\right\rangle_\rho.
\end{aligned}
\label{eq:sigma-twirl}
\end{equation}
The probe site $x$ lies in $A$ and its partner $y$ lies in $B$. Using Eq.~\eqref{eq:endpoint-kraus}, each term in the second line therefore expands into products of operators supported in $A$ and $B$. We can therefore use Eq.~\eqref{eq:independent-rotation} to rotate the part supported in $A$. Since $E_A$ commutes with $\mathcal U_A(h)$, this rotation acts only on the insertion Kraus operators. Averaging over the Haar measure gives the third line, where
\begin{equation}
\begin{aligned}
K^\Gamma_{ab;xy}(h)
&\equiv\mathcal U_A(h)K^\Gamma_{ab;xy}\mathcal U_A(h)^\dagger\\
&=\frac{1}{\sqrt{d_\Gamma}}D^\Gamma(g_x^{-1}hg_y)_{ab}\\
&=\frac{1}{\sqrt{d_\Gamma}}\sum_{m,n}
\bigl(D^\Gamma_{ma;x}\bigr)^\dagger
D^\Gamma(h)_{mn}D^\Gamma_{nb;y}.
\end{aligned}
\label{eq:rotated-kraus}
\end{equation}
Irreducibility gives the Haar orthogonality relation
\begin{equation}
\int_G\dd h\,D^\Gamma(h)_{mn}
\overline{D^\Gamma(h)_{m'n'}}
=\frac{\delta_{mm'}\delta_{nn'}}{d_\Gamma}.
\label{eq:haar-orthogonality}
\end{equation}
Substituting Eqs.~\eqref{eq:rotated-kraus} and \eqref{eq:haar-orthogonality} into Eq.~\eqref{eq:sigma-twirl}, and then applying Eq.~\eqref{eq:separated-expectations}, gives
\begin{equation}
\begin{aligned}
&P_{\sigma_\Gamma}(z_1,\ldots,z_k)\\
&=\frac{1}{d_\Gamma^2}\sum_{a,b,m,n}
\Bigl\langle
\left[D^\Gamma_{ma;x}E_A\bigl(D^\Gamma_{ma;x}\bigr)^\dagger\right]\\
&\hspace{3.2cm}\times
\left[\bigl(D^\Gamma_{nb;y}\bigr)^\dagger E_BD^\Gamma_{nb;y}\right]
\Bigr\rangle_\rho\\
&=\left[\frac{1}{d_\Gamma}\sum_{a,m}
\left\langle D^\Gamma_{ma;x}E_A
\bigl(D^\Gamma_{ma;x}\bigr)^\dagger\right\rangle_\rho\right]\\
&\quad\times\left[\frac{1}{d_\Gamma}\sum_{b,n}
\left\langle\bigl(D^\Gamma_{nb;y}\bigr)^\dagger
E_BD^\Gamma_{nb;y}\right\rangle_\rho\right].
\end{aligned}
\label{eq:sigma-probability-product}
\end{equation}
The first bracket depends only on the earlier record, and the second depends only on the $k$th outcome. By the completeness of the measurements, $\sum_{z_k}E_B=I$ and $\sum_{z_1,\ldots,z_{k-1}}E_A=I$, so each bracket sums to one over its own outcomes and is the corresponding marginal probability. Consequently,
\begin{equation}
\begin{aligned}
P_{\sigma_\Gamma}(z_1,\ldots,z_k)
={}&P_{\sigma_\Gamma}(z_1,\ldots,z_{k-1})\\
&\times P_{\sigma_\Gamma,k}(z_k).
\end{aligned}
\label{eq:sigma-record-factorization}
\end{equation}
Thus the $k$th outcome is independent of the joint outcomes of all earlier measurements.

Applying Eqs.~\eqref{eq:rho-record-factorization} and \eqref{eq:sigma-record-factorization} successively gives
\begin{equation}
P_\omega(z_1,\ldots,z_m)
=\prod_{k=1}^mP_{\omega,k}(z_k),
\qquad \omega\in\{\rho,\sigma_\Gamma\}.
\label{eq:appendix-record-factorization}
\end{equation}
The measurement outcomes are thus independent in both $\rho$ and $\sigma_\Gamma$, for any probe irrep $\Gamma$.
\section{One-loop flow of the stiffness matrix}
\label{app:rg}

This appendix gives the matrix RG equation used in Sec.~\ref{sec:rg-flow} and derives the initial decrease and concavity of the average stiffness. 

\subsection{Matrix beta function}
\label{app:matrix-beta}

Define the currents as $(g^{(\alpha)})^{-1}\partial_\mu g^{(\alpha)}=i\bm\omega_\mu^{(\alpha)}\cdot\bm\sigma/2$. With $\tr(\sigma^a\sigma^b)=2\delta^{ab}$, the action in Eq.~\eqref{eq:coupled-pcm-action} becomes
\begin{equation}
S_Q=\frac12\int\dd^2\mathbf r\sum_{\mu=1}^2
\sum_{\alpha,\beta=1}^{Q-1}
K_{\alpha\beta}\,\bm\omega_\mu^{(\alpha)}\cdot\bm\omega_\mu^{(\beta)}.
\label{eq:current-action}
\end{equation}
We use the one-loop flow for coupled principal chiral models in Eqs.~(2.9)--(2.11) of Ref.~\cite{Delduc2021RG}, specialized to symmetric couplings $K_{\alpha \beta} = K_{\beta \alpha}$ and zero Wess-Zumino levels. In the normalization of Eq.~\eqref{eq:current-action}, with the RG scale increasing toward long distances, the result is
\begin{equation}
\frac{\dd K_{\alpha\beta}}{\dd s}
=-\frac{1}{2\pi}\mathcal R_{\alpha\beta}[K],
\qquad f=K^{-1},
\label{eq:appendix-matrix-flow}
\end{equation}
where
\begin{equation}
\mathcal R_{\alpha\beta}
=\delta_{\alpha\beta}-K_{\alpha\beta}f_{\alpha\beta}
+\frac12\sum_{\gamma,\delta=1}^{Q-1}
K_{\alpha\gamma}f_{\gamma\delta}^{\,2}K_{\delta\beta}.
\label{eq:explicit-ricci}
\end{equation}
Here $f_{\gamma\delta}^{\,2}$ denotes the square of that matrix element. This is the one-loop RG equation quoted in the main text, Eq.~\eqref{eq:matrix-rg-flow}.

\subsection{Initial flow of the average stiffness}
\label{app:initial-flow}

The average stiffness in Eq.~\eqref{eq:average-stiffness} measures the geometric mean of the matrix eigenvalues relative to their bare values. Differentiating its logarithm gives
\begin{equation}
\begin{aligned}
\frac{\dd\log\KavQ}{\dd s}
&=\frac{1}{Q-1}\Tr\!\left(f\frac{\dd K}{\dd s}\right)\\
&=-\frac{\Tr(f\mathcal R)}{2\pi(Q-1)}.
\end{aligned}
\label{eq:appendix-average-flow}
\end{equation}
The trace is over the $Q-1$ replica indices. Contracting Eq.~\eqref{eq:explicit-ricci} with $f$ and using $fK=I$ gives the useful identity
\begin{equation}
\Tr(f\mathcal R)
=\Tr f-\frac12\sum_{\alpha,\beta=1}^{Q-1}
K_{\alpha\beta}f_{\alpha\beta}^{\,2}.
\label{eq:ricci-trace}
\end{equation}
At the bare point in Eq.~\eqref{eq:bare-stiffness-matrix}, the inverse matrix is
\begin{equation}
f_{\alpha\beta}(0)
=\frac{2}{K_0}\left[\min(\alpha,\beta)-\frac{\alpha\beta}{Q}\right].
\label{eq:bare-inverse}
\end{equation}
Summing its diagonal elements yields
\begin{equation}
\Tr f(0)=\frac{Q^2-1}{3K_0}.
\label{eq:bare-inverse-trace}
\end{equation}
Only the diagonal and adjacent entries of $K(0)$ contribute to the second term in Eq.~\eqref{eq:ricci-trace}. Their sum is
\begin{equation}
\frac12\sum_{\alpha,\beta}
K_{\alpha\beta}(0)f_{\alpha\beta}(0)^2
=\frac{(Q-1)(Q^2-Q+1)}{3QK_0}.
\label{eq:bare-quadratic-sum}
\end{equation}
It follows that
\begin{equation}
\left.\Tr(f\mathcal R)\right|_{s=0}
=\frac{(Q-1)(2Q-1)}{3QK_0}.
\label{eq:bare-ricci-trace}
\end{equation}
Since $\KavQ(0)=K_0$, substituting this into Eq.~\eqref{eq:appendix-average-flow} gives
\begin{equation}
\left.\frac{\dd\KavQ}{\dd s}\right|_{s=0}
=-\frac{2Q-1}{6\pi Q}
\xrightarrow{Q\to1}-\frac{1}{6\pi}.
\label{eq:appendix-initial-slope}
\end{equation}
The average stiffness therefore initially decreases, including after replica continuation $Q \to 1$.

\subsection{Concavity along the one-loop flow}
\label{app:concavity}

To determine whether this decrease continues along the RG flow, we differentiate Eq.~\eqref{eq:appendix-average-flow} once more. A dot will denote $\dd/\dd s$. Differentiating $fK=I$ gives
\begin{equation}
\dot f=-f\dot Kf=\frac{1}{2\pi}f\mathcal Rf.
\label{eq:inverse-flow}
\end{equation}
Consequently,
\begin{equation}
\frac{\dd}{\dd s}\Tr(f\mathcal R)
=\frac{1}{2\pi}\Tr[(f\mathcal R)^2]
+\Tr(f\dot{\mathcal R}).
\label{eq:trace-derivative-full}
\end{equation}
Using $\ddot K_{\mathrm{av},Q}/\KavQ=\partial_s^2\log\KavQ+(\partial_s\log\KavQ)^2$ then gives the full expression
\begin{equation}
\begin{aligned}
\frac{\ddot K_{\mathrm{av},Q}}{\KavQ}
={}&\frac{1}{4\pi^2}
\left[\left(\frac{\Tr(f\mathcal R)}{Q-1}\right)^2
-\frac{\Tr[(f\mathcal R)^2]}{Q-1}\right]\\
&-\frac{\Tr(f\dot{\mathcal R})}{2\pi(Q-1)}.
\end{aligned}
\label{eq:appendix-second-derivative}
\end{equation}
The last term is the change of the Ricci tensor itself as the stiffness matrix runs. We now show directly that its contraction with $f$ vanishes for Eq.~\eqref{eq:explicit-ricci}.

Use $\circ$ to denote multiplication of matrix elements, so that $(f\circ f)_{\alpha\beta}=f_{\alpha\beta}^2$. Equation~\eqref{eq:explicit-ricci} reads
\begin{equation}
\mathcal R=I-K\circ f+\frac12K(f\circ f)K.
\label{eq:ricci-elementwise}
\end{equation}
Differentiating the last term and using $fK=Kf=I$ gives
\begin{equation}
\begin{aligned}
\frac12\Tr\!\left[f\frac{\dd}{\dd s}\bigl(K(f\circ f)K\bigr)\right]
={}&\sum_{\alpha,\beta}
\bigl[f_{\alpha\beta}^2\dot K_{\alpha\beta}
+K_{\alpha\beta}f_{\alpha\beta}\dot f_{\alpha\beta}\bigr]\\
={}&\Tr\!\left[f\frac{\dd}{\dd s}(K\circ f)\right].
\end{aligned}
\label{eq:ricci-derivative-cancellation}
\end{equation}
Thus the derivatives of the last two terms in Eq.~\eqref{eq:ricci-elementwise} cancel after contraction with $f$:
\begin{equation}
\Tr(f\dot{\mathcal R})=0.
\label{eq:ricci-derivative-zero}
\end{equation}
This identity follows from the explicit matrix expression for the Ricci tensor $\mathcal{R}$.

For positive $K$, the matrix $f\mathcal R$ is similar to the real symmetric matrix $K^{-1/2}\mathcal R K^{-1/2}$. The Cauchy-Schwarz inequality applied to its $Q-1$ eigenvalues gives
\begin{equation}
\bigl[\Tr(f\mathcal R)\bigr]^2
\le(Q-1)\Tr[(f\mathcal R)^2].
\label{eq:ricci-cauchy-schwarz}
\end{equation}
Equations~\eqref{eq:appendix-second-derivative} and \eqref{eq:ricci-derivative-zero} therefore imply
\begin{equation}
\frac{\dd^2\KavQ}{\dd s^2}\le0
\label{eq:appendix-concavity}
\end{equation}
for integer $Q>1$, as long as $K$ remains positive. Once the average stiffness starts decreasing, its decrease cannot slow down within the one-loop RG flow. Assuming that this concavity also holds under the replica continuation $Q\to 1$, as in Sec.~\ref{sec:rg-flow}, combining Eqs.~\eqref{eq:appendix-initial-slope} and~\eqref{eq:appendix-concavity} gives
\begin{equation}
\frac{\dd\Kav}{\dd s}\le-\frac{1}{6\pi},
\qquad \Kav(s)\le K_0-\frac{s}{6\pi}.
\label{eq:appendix-average-bound}
\end{equation}
These inequalities allow us to estimate the scale at which the weak-coupling approximation breaks down.
\section{Stiffness measured by the fidelity probe}
\label{app:probe}

This appendix derives the effective probe stiffness measured by the fidelity correlator and its initial flow. We first obtain the probe stiffness by allowing the other replica fields to relax around a fixed smooth rotation of the probed replica. We then evaluate its slope under RG at the bare point.

\subsection{Effective energy of a probe rotation}
\label{app:probe-energy}

At even integer $Q$, the probe in Eq.~\eqref{eq:probe-character} measures $g^{(Q/2)}$ in the gauge $g^{(Q)}=I$. Expand $g^{(\alpha)}=\exp(i\bm\pi^{(\alpha)}\cdot\bm\sigma/2)$ around a uniform configuration. To quadratic order, Eq.~\eqref{eq:coupled-pcm-action} becomes
\begin{equation}
S_Q^{(2)}=\frac12\int\dd^2\mathbf r
\sum_{\alpha,\beta=1}^{Q-1}
K_{\alpha\beta}(s)\,
\nabla\bm\pi^{(\alpha)}\cdot\nabla\bm\pi^{(\beta)}.
\label{eq:gaussian-replica-action}
\end{equation}
Fix $\bm\pi^{(Q/2)}=\bm\pi$ and integrate over the other fields. Since the action is Gaussian, the resulting gradient energy is obtained by minimizing over them. Writing $f=K^{-1}$, the minimizing configuration is
\begin{equation}
\bm\pi^{(\alpha)}
=\frac{f_{\alpha,Q/2}}{f_{Q/2,Q/2}}\bm\pi.
\label{eq:relaxed-replica-twist}
\end{equation}
Substituting it into Eq.~\eqref{eq:gaussian-replica-action} gives
\begin{equation}
\begin{aligned}
S_{\mathrm{twist}}
&=\frac{1}{2f_{Q/2,Q/2}}\int\dd^2\mathbf r\,|\nabla\bm\pi|^2\\
&=\frac{\KprQ}{8}\int\dd^2\mathbf r\,|\nabla\bm\pi|^2,
\end{aligned}
\label{eq:appendix-twist-action}
\end{equation}
so
\begin{equation}
\KprQ(s)=\frac{4}{f_{Q/2,Q/2}(s)}.
\label{eq:appendix-probe-stiffness}
\end{equation}
The Gaussian determinant from the remaining fields is independent of the fixed rotation. At the bare point, Eq.~\eqref{eq:bare-inverse} gives $f_{Q/2,Q/2}(0)=Q/(2K_0)$ and hence $\KprQ(0)=8K_0/Q$.

\subsection{Initial flow of the probe stiffness}
\label{app:probe-initial-flow}

We now evaluate the initial flow of the probe stiffness, which gives Eq.~\eqref{eq:probe-initial-flow}. Write $p=Q/2$ for the probed replica. Differentiating Eq.~\eqref{eq:appendix-probe-stiffness} and using the flow of $f$ in Eq.~\eqref{eq:inverse-flow} gives
\begin{equation}
\frac{\dd\KprQ}{\dd s}
=-\frac{2}{\pi}\,
\frac{(f\mathcal Rf)_{pp}}{f_{pp}^2}.
\label{eq:probe-flow}
\end{equation}
Substituting the explicit Ricci tensor in Eq.~\eqref{eq:explicit-ricci} and using $fK=Kf=I$, we obtain
\begin{equation}
\begin{aligned}
(f\mathcal Rf)_{pp}
={}&\frac12f_{pp}^2+\sum_{\alpha}f_{\alpha p}^2\\
&-\sum_{\alpha,\beta}f_{p\alpha}K_{\alpha\beta}f_{\alpha\beta}f_{\beta p}.
\end{aligned}
\label{eq:probe-flow-terms}
\end{equation}
At the bare point, Eq.~\eqref{eq:bare-inverse} gives $f_{\alpha p}(0)=\min(\alpha,Q-\alpha)/K_0$, and in particular $f_{pp}(0)=Q/(2K_0)$. Only the diagonal and adjacent entries of $K(0)$ in Eq.~\eqref{eq:bare-stiffness-matrix} contribute to the second sum. The two sums are then
\begin{equation}
\begin{aligned}
\sum_{\alpha}f_{\alpha p}^2
&=\frac{Q(Q^2+2)}{12K_0^2},\\
\sum_{\alpha,\beta}f_{p\alpha}K_{\alpha\beta}f_{\alpha\beta}f_{\beta p}
&=\frac{Q^3+2Q^2-4Q+4}{12K_0^2}.
\end{aligned}
\label{eq:probe-bare-sums}
\end{equation}
Combining these expressions, we obtain
\begin{equation}
\left.\frac{\dd\KprQ}{\dd s}\right|_{s=0}
=-\frac{1}{\pi}\left[1-\frac{4(Q-1)(Q-2)}{3Q^2}\right]
\xrightarrow{Q\to1}-\frac{1}{\pi}.
\label{eq:probe-initial-slope}
\end{equation}
The right-hand side is an explicit function of $Q$, which we continue to $Q\to1$. Together with $\KprQ(0)=8K_0/Q$, this gives Eq.~\eqref{eq:probe-initial-flow}. The correction is of order $s^2/K_0$, because the Ricci tensor in Eq.~\eqref{eq:explicit-ricci} does not change when $K$ is multiplied by a constant, so we have the scaling form $K(s)=K_0\,\mathcal F(s/K_0)$, where the matrix function $\mathcal F$ does not depend on $K_0$. Thus the interactions between spin waves initially reduce the probe stiffness in the replica limit.

\end{document}